\documentclass{article}
\PassOptionsToPackage{numbers,sort&compress}{natbib}
\usepackage[sglblindworkshop,final]{neurips_2026}
\usepackage[utf8]{inputenc}
\usepackage[T1]{fontenc}
\usepackage{mathptmx}
\usepackage[scaled=0.92]{helvet}
\usepackage{url}
\usepackage{booktabs}
\usepackage{amsfonts}
\usepackage{amsmath}
\usepackage{nicefrac}
\usepackage{microtype}
\usepackage[table]{xcolor}
\usepackage{graphicx}
\usepackage{multirow}
\usepackage{tikz}
\usetikzlibrary{positioning,arrows.meta}
\usepackage{tabularx}
\usepackage{array}
\usepackage[font=small,labelfont=bf,labelsep=period,skip=4pt]{caption}
\usepackage{hyperref}
\usepackage{doi}
\definecolor{linkblue}{HTML}{1F4E8C}
\definecolor{oursbg}{HTML}{EEF3FA}
\hypersetup{
  colorlinks=true, linkcolor=linkblue, citecolor=linkblue, urlcolor=linkblue,
  pdftitle={Beyond Recognition Accuracy: Efficient CPU Streaming ASR for Dysarthric Speech},
  pdfauthor={Sanjid Hasan, Zaina Rahman, Suhita Islam Aurthi, Md Rashaduzzaman Rakib, Sadia Jahan Turabe, Md. Wasif Rahman},
  pdfkeywords={dysarthric speech, streaming ASR, Zipformer, INT8 quantization}
}
\setcitestyle{square,citesep={,}}
\definecolor{stageblue}{HTML}{426A9A}
\definecolor{stageteal}{HTML}{328C87}
\definecolor{stagepurple}{HTML}{79689B}
\definecolor{stageamber}{HTML}{B88943}
\definecolor{stagegreen}{HTML}{54866B}
\definecolor{stagerose}{HTML}{AD6971}

\title{Beyond Recognition Accuracy: Efficient CPU Streaming ASR for Dysarthric Speech}
\workshoptitle{Speech Accessibility Project Challenge 2 (SAPC2)}

\author{%
  \textbf{Sanjid Hasan}$^{1}$ \quad
  \textbf{Zaina Rahman}$^{2}$ \quad
  \textbf{Suhita Islam Aurthi}$^{2}$ \\[3pt]
  \textbf{Md Rashaduzzaman Rakib}$^{2}$ \quad
  \textbf{Sadia Jahan Turabe}$^{2}$ \quad
  \textbf{Md.\ Wasif Rahman}$^{2}$ \\[5pt]
  $^{1}$Dept.\ of Electrical and Electronic Engineering \quad
  $^{2}$Dept.\ of Computer Science and Engineering \\
  Khulna University of Engineering and Technology, Khulna 9203, Bangladesh \\[5pt]
  \texttt{\{hasan2203090,rahman2207021,aurthi2207052,} \\
  \texttt{rakib2307038,turabe2307065,rahman2307101\}@stud.kuet.ac.bd}
}
\begin{document}

\maketitle

\begin{abstract}
Real-time dysarthric speech recognition is difficult because articulation varies widely across speakers while streaming systems must run under strict CPU latency limits. We present our Track 2 (Streaming ASR) system for the Speech Accessibility Project Challenge 2 (SAPC2). We fine-tuned a 66.1M-parameter causal Zipformer transducer on the SAPC2 training set, supplemented with TORGO recordings and 41,850 synthetic utterances from Qwen and Kokoro TTS. Training used randomized causal chunk sizes, SpecAugment, and acoustic perturbations. We also expanded the vocabulary from 500 to 510 tokens to emit digits directly while keeping the original token IDs intact. For CPU deployment, we exported the model to mixed-precision INT8 ONNX and streamed 100-ms audio chunks through \texttt{sherpa-onnx}. On the official Test1 leaderboard, our greedy model reached 22.18\% CER and 31.73\% WER—beating the 34.59\% CER baseline—with a 1.38\,s median stable first-token latency and 117\,ms last-token delay. On a 100-recording local subset, 4-path beam search further lowered WER to 19.47\% (12.59\% CER). Perceptual annotations of 437 samples show that recognition errors track perceived speech clarity (19.30\% WER on clear vs.\ 57.28\% on unclear speech) at least as strongly as medical etiology. Finally, we introduce Cadrate ASR, a 2.70M-parameter dual-rate CNN--GRU prototype that cuts CPU compute time below Zipformer, highlighting the trade-off between raw inference speed and recognition accuracy.\par
\vspace{2pt}
\noindent\textbf{Index Terms}: Dysarthric Speech, Streaming ASR, Zipformer Transducer, INT8 Quantization, Perceptual Analysis
\end{abstract}

\section{Introduction}

Dysarthria is a motor speech disorder linked to neurological conditions such as Parkinson's disease, cerebral palsy, ALS, Down syndrome, and stroke. It disrupts vocal control and articulation, producing slurred, slow, or irregular speech that varies across speakers and even within a single utterance \cite{rudzicz2012torgo, hasegawa2024community}. Standard ASR models trained on typical voices struggle with this variability. Streaming ASR makes the problem even harder. A streaming model must emit text incrementally from short audio chunks without seeing future context.

Earlier Speech Accessibility Project (SAP) systems relied on heavy offline models like Parakeet-TDT 1.1B \cite{takahashi2025fine} and Whisper large-v3 \cite{radford2023whisper, wang2025self, tan2025cba} running on GPUs \cite{zheng2025interspeech}. The Speech Accessibility Project Challenge 2 (SAPC2) shifts the focus to real-time accessibility \cite{sapc2website2026}. In Track 2, systems process incoming 100-ms audio chunks strictly on CPU hardware \cite{sapc2track2kit2026}. Models are judged on both accuracy—character error rate (CER) and word error rate (WER)—and responsiveness, measured via stable time to first token (TTFT-stable) and time to last token (TTLT). How compact, causal transducers navigate this accuracy--latency trade-off remains an open question.

To address this, we adapt a pretrained 66.1M-parameter causal Zipformer transducer \cite{yao2024zipformer} on the full 742.72-hour SAPC2 training set, supplemented with TORGO \cite{rudzicz2012torgo} and 41,850 synthetic TTS utterances. We train with randomized causal chunk sizes, SpecAugment \cite{park2019specaugment}, and a transplanted 510-token vocabulary \cite{hasan2026tokenizer} that adds ten digit tokens (\texttt{0}--\texttt{9}) without overwriting pretrained weights. Deployed on CPU as a mixed-precision INT8 ONNX model via \texttt{sherpa-onnx} \cite{sherpaonnx}, our greedy submission hits 22.18\% CER and 31.73\% WER on the official Test1 leaderboard. This beats the 34.59\% CER challenge baseline while maintaining a 1.38\,s median TTFT-stable and 117\,ms median TTLT.

Beyond our leaderboard submission, we present three key findings:
\begin{itemize}
    \item \textbf{Decoding vs.\ Latency:} Without retraining, switching from greedy search to 4-path modified beam search drops local WER from 22.02\% to 19.47\% (12.59\% CER), with only a minor increase in total CPU decode time.
    \item \textbf{Perceptual Error Stratification:} Comparing Zipformer against FastConformer \cite{rekesh2023fast} and Nemotron INT4 across 437 manually annotated samples reveals that WER jumps from 19.30\% on clear dysarthric speech to 57.28\% on unclear speech—showing that perceived vocal clarity drives ASR errors just as strongly as clinical etiology.
    \item \textbf{Extreme Efficiency Limits:} We build \textbf{Cadrate ASR}, a 2.70M-parameter dual-rate causal CNN--GRU prototype trained from scratch. While it beats Zipformer in CPU real-time factor and P95 chunk latency, its lower accuracy suggests that ultra-fast architectures still need large-scale pretraining to handle disordered speech.
\end{itemize}

\begin{figure}[t]
\centering
\begin{tikzpicture}[
    scale=0.86,
    transform shape,
    card/.style={
        rectangle,
        rounded corners=2pt,
        line width=0.65pt,
        text width=2.15cm,
        minimum height=2.15cm,
        inner sep=2.5pt,
        align=center
    },
    arrow/.style={
        -{Stealth[length=1.5mm]},
        draw=black!55,
        line width=0.7pt
    }
]
\node[card, draw=stageblue!75!black, fill=stageblue!8] (data) {
    \textcolor{stageblue}{\scriptsize\bfseries 01}\\[1pt]
    \textcolor{stageblue}{\bfseries\small SAPC2 Data}\\[2pt]
    \textcolor{stageblue}{\rule{1.4cm}{0.5pt}}\\[3pt]
    {\sffamily\fontsize{7.0}{8.2}\selectfont
    336,075 train utts\\
    742.72h + 41.8k TTS\\
    \textbf{TORGO + Aug}}
};
\node[card, draw=stageteal!75!black, fill=stageteal!8, right=0.18cm of data] (text) {
    \textcolor{stageteal}{\scriptsize\bfseries 02}\\[1pt]
    \textcolor{stageteal}{\bfseries\small Text \& Vocab}\\[2pt]
    \textcolor{stageteal}{\rule{1.4cm}{0.5pt}}\\[3pt]
    {\sffamily\fontsize{7.0}{8.2}\selectfont
    Normalized targets\\
    Disfluency removal\\
    500$\rightarrow$510 BPE}
};
\node[card, draw=stagepurple!75!black, fill=stagepurple!8, right=0.18cm of text] (model) {
    \textcolor{stagepurple}{\scriptsize\bfseries 03}\\[1pt]
    \textcolor{stagepurple}{\bfseries\small Adaptation}\\[2pt]
    \textcolor{stagepurple}{\rule{1.4cm}{0.5pt}}\\[3pt]
    {\sffamily\fontsize{7.0}{8.2}\selectfont
    Causal Zipformer\\
    16/32f chunks\\
    SpecAugment}
};
\node[card, draw=stageamber!75!black, fill=stageamber!8, right=0.18cm of model] (export) {
    \textcolor{stageamber}{\scriptsize\bfseries 04}\\[1pt]
    \textcolor{stageamber}{\bfseries\small ONNX Export}\\[2pt]
    \textcolor{stageamber}{\rule{1.4cm}{0.5pt}}\\[3pt]
    {\sffamily\fontsize{7.0}{8.2}\selectfont
    Graph optimization\\
    INT8 encoder/joiner\\
    FP32 predictor}
};
\node[card, draw=stagegreen!75!black, fill=stagegreen!8, right=0.18cm of export] (stream) {
    \textcolor{stagegreen}{\scriptsize\bfseries 05}\\[1pt]
    \textcolor{stagegreen}{\bfseries\small CPU Streaming}\\[2pt]
    \textcolor{stagegreen}{\rule{1.4cm}{0.5pt}}\\[3pt]
    {\sffamily\fontsize{7.0}{8.2}\selectfont
    \texttt{sherpa-onnx}\\
    100-ms chunks\\
    Greedy / Beam-4}
};
\node[card, draw=stagerose!75!black, fill=stagerose!8, right=0.18cm of stream] (eval) {
    \textcolor{stagerose}{\scriptsize\bfseries 06}\\[1pt]
    \textcolor{stagerose}{\bfseries\small Evaluation}\\[2pt]
    \textcolor{stagerose}{\rule{1.4cm}{0.5pt}}\\[3pt]
    {\sffamily\fontsize{7.0}{8.2}\selectfont
    WER \& CER\\
    TTFT-stable / TTLT\\
    Perceptual audit}
};
\draw[arrow] (data.east) -- (text.west);
\draw[arrow] (text.east) -- (model.west);
\draw[arrow] (model.east) -- (export.west);
\draw[arrow] (export.east) -- (stream.west);
\draw[arrow] (stream.east) -- (eval.west);
\end{tikzpicture}
\caption{Overview of our SAPC2 Track 2 streaming ASR pipeline, spanning domain-specific data curation, digit-extended vocabulary transplantation, causal Zipformer fine-tuning, mixed-precision INT8 ONNX export, and multi-dimensional accuracy--latency evaluation.}
\label{fig:sapc2_pipeline}
\end{figure}
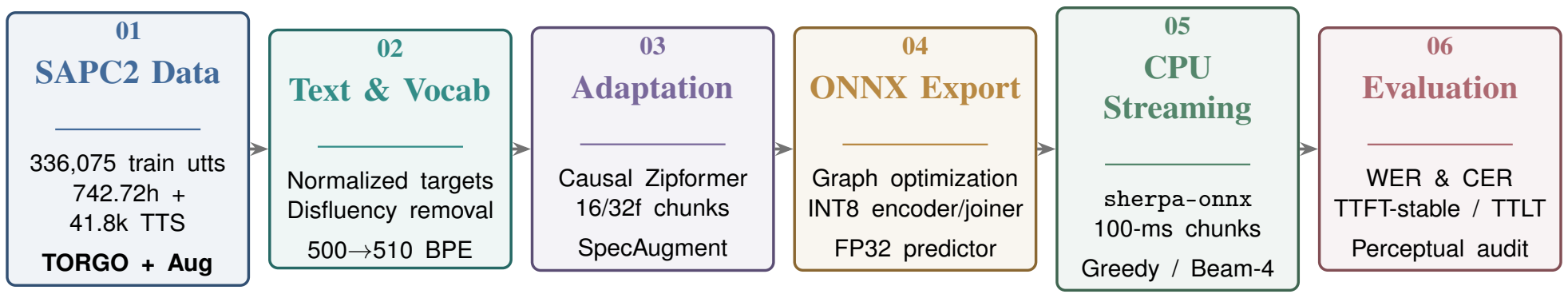

\section{Related Work}

\paragraph{Dysarthric Speech Recognition and SAP Challenges.}
Early dysarthric ASR research focused on small-scale corpora such as UA-Speech \cite{kim2008uaspeech}, TORGO \cite{rudzicz2012torgo}, and EasyCall \cite{turrisi2021easycall}, which contain isolated words or short commands from few speakers. The Speech Accessibility Project (SAP) \cite{hasegawa2024community} enabled large-scale, speaker-independent modeling and established the 2025 SAP Challenge \cite{zheng2025interspeech}. Top-performing 2025 systems adapted large offline backbones: Takahashi et al.\ \cite{takahashi2025fine} fine-tuned Parakeet-TDT 1.1B with speed perturbation and wide-beam decoding, while Wang et al.\ \cite{wang2025self} applied self-training to Whisper large-v3. Other competitive approaches explored pathology-aware speech encoding \cite{baumann2025pathology}, controllable LLM-prompted synthetic speech \cite{wagner2025personalized}, model merging \cite{ducorroy2025robust}, and curriculum-based AdaLoRA fine-tuning \cite{tan2025cba}. However, all of these systems relied on non-causal full-utterance attention and GPU inference, rendering them incompatible with SAPC2 Track 2's strict CPU streaming constraints \cite{sapc2website2026}.

\paragraph{Streaming Architectures and On-Device Deployment.}
Incremental speech recognition relies on causal transducers such as RNN-T \cite{graves2012rnnt} and efficient encoders including Zipformer \cite{yao2024zipformer}, FastConformer \cite{rekesh2023fast}, and ergodic streaming models like Moonshine v2 \cite{kudlur2026moonshine}. Deploying these models on CPU requires aggressive quantization and runtime optimization \cite{banfic2026pushing, sherpaonnx}. Crucially, raw computational speed (e.g., real-time factor) does not fully capture user-perceived responsiveness, which depends heavily on token emission delay, partial hypothesis stability, and endpointing \cite{shangguan2021dissecting}. We therefore evaluate both stable first-token latency (TTFT-stable) and finalization delay (TTLT) across quantized streaming candidates.

\paragraph{Data Augmentation and Vocabulary Adaptation.}
Spectral masking via SpecAugment \cite{park2019specaugment}, synthetic TTS data generation \cite{wagner2025personalized}, and multi-stage acoustic perturbations \cite{hasan2026make} improve ASR robustness under domain shift. Simultaneously, subword vocabulary adaptation techniques such as tokenizer transplantation \cite{hasan2026tokenizer} allow models to emit domain-specific tokens without destroying pretrained weights. We combine conservative digit-token transplantation with multi-source augmentation to stabilize streaming transducer decoding on dysarthric speech.

\section{Dataset Preparation and Augmentation}
\label{sec:data}

\begin{table}[t]
\centering
\caption{Summary of SAPC2 corpus splits, speaker etiology breakdown, and augmentation sources.}
\label{tab:data_summary}

\small
\setlength{\tabcolsep}{5pt}
\renewcommand{\arraystretch}{1.25}

\begin{tabular*}{\textwidth}{@{\extracolsep{\fill}} l r r r p{0.32\textwidth}}
\toprule
\textbf{Dataset Split / Source} &
\textbf{Utterances} &
\textbf{Hours} &
\textbf{Speakers} &
\textbf{Key Characteristics \& Distribution} \\
\midrule

SAPC2 Train \cite{hasegawa2024community, sapc2website2026}
& 336,075 & 742.72 & 875
& PD: 311, CP: 167, ALS: 167, DS: 145, Stroke: 85 \\

SAPC2 Dev \cite{sapc2website2026}
& 47,929 & 106.62 & 124
& 0\% speaker overlap; 20.02\% text prompt overlap \\

Synthetic TTS (Qwen + Kokoro)
& 41,850 & --- & ---
& Timing, channel, and volume perturbations \\

TORGO + 6-Stage Acoustic Aug.
& Suppl. & --- & ---
& Noise, $0.9\times$ stretch, $+2$\,st pitch, 4\,kHz LPF, echo, reverb \\

\bottomrule
\end{tabular*}
\end{table}

\noindent\textbf{Corpus Dynamics and Normalization.} Table~\ref{tab:data_summary} summarizes our training and evaluation data. The SAPC2 Train and Dev splits have zero speaker overlap, enforcing strict zero-shot speaker evaluation \cite{hasegawa2024community, sapc2website2026}. Most recordings (82\%) are under 10\,s; ALS speakers average the longest utterances (8.97\,s) due to slower speech, while Down syndrome speakers average the shortest (6.73\,s). Although every audio recording is unique, 68\% of training files share repeated voice-assistant commands (e.g., \textit{``Start listening.''}, \textit{``Hey Google.''}, \textit{``Alexa.''}, each spoken over 2,100 times across 830+ speakers). We trained on the disfluency-free normalized transcripts, yielding 88,694 unique text targets.

\noindent\textbf{Synthetic and Acoustic Augmentation.} To boost lexical and acoustic diversity, we added TORGO dysarthric speech \cite{rudzicz2012torgo} and 41,850 synthetic clips from Qwen-TTS and Kokoro-TTS \cite{kokoro2025}. Inspired by extreme acoustic hardening \cite{hasan2026make}, we also built a 6-stage distortion pipeline—cascading Gaussian noise ($\sigma=0.02$), $0.9\times$ time stretch, $+2$-semitone pitch shift, 4\,kHz Butterworth low-pass filtering, single-tap echo, and five-tap reverb—to separate channel degradation from dysarthric articulation (see Appendix~\ref{app:augmentation}).

\section{Streaming ASR Architectures and Deployment}
\label{sec:system}

\subsection{Primary System: Causal Zipformer and Vocabulary Transplantation}
We build our primary Track 2 submission on a pretrained streaming Zipformer RNN-T model ($\sim$66.1M parameters) trained via the Icefall framework \cite{yao2024zipformer, icefall}. Its multi-rate causal encoder processes 80-dimensional log-Mel filterbank features incrementally without future lookahead, paired with a stateless prediction network and pruned transducer loss.

Because normalized SAPC2 transcripts contain numerals that the base 500-token BPE vocabulary decomposes sub-optimally, we applied conservative vocabulary expansion \cite{hasan2026tokenizer} from 500 to 510 tokens by appending the ten ASCII digits (\texttt{0}--\texttt{9}). To avoid catastrophic forgetting, the original 500 embedding and joiner projection rows were preserved intact, while the 10 new token rows were initialized with scaled Gaussian noise and zero bias.

We fine-tuned the model on a single NVIDIA RTX 4070 GPU (12\,GB VRAM) using FP16 mixed precision, a base learning rate of $3\times 10^{-5}$, duration-based dynamic batching ($\le 120$\,s per batch), and SpecAugment \cite{park2019specaugment}. To match the 100-ms streaming harness \cite{sapc2track2kit2026}, training randomized causal chunk sizes between 16 and 32 frames with left-context lengths of 128 or 256 frames. Validation loss and streaming WER were tracked across 19 epochs, with Epoch 19 (E19) selected as our primary checkpoint. For CPU execution, we exported the E19 checkpoint to ONNX, applied INT8 dynamic quantization to the encoder and joiner while keeping the lightweight predictor in FP32, and deployed via \texttt{sherpa-onnx} \cite{sherpaonnx}. We evaluate both greedy decoding (official submission) and 4-path modified beam search with 0.96\,s--1.28\,s tail padding.

\subsection{Proposed Prototype: Cadrate ASR}
\label{sec:cadrate}
To investigate the lower bound of CPU compute and state memory, we developed \textbf{Cadrate ASR}, a compact 2.70M-parameter causal dual-rate architecture trained from scratch. Cadrate ASR stacks 4 consecutive 100-Hz filterbank frames into a 25-Hz fast acoustic pathway (256 channels, 8 gated depthwise dilated convolutional blocks with kernel size $k=7$ and dilations $\{1,2,4,8\}$) alongside a 12.5-Hz slow contextual pathway (192 channels, 4 causal convolutional blocks followed by a unidirectional GRU). A channel-wise sigmoid-gated additive fusion module injects the slow recurrent context into the fast pathway while strictly preserving causal alignment, followed by a framewise CTC head. Unlike Zipformer's attention caches and RNN-T decoder, Cadrate ASR maintains a fixed 249\,KiB neural state (63,744 FP32 values) across chunks and uses greedy CTC decoding. Table~\ref{tab:brief_arch_comparison} summarizes both systems; full mathematical formulations and complexity derivations are provided in Appendix~\ref{app:cadrate}.

\begin{table}[t]
\centering
\caption{Architectural and deployment comparison between our adapted Zipformer system and our proposed Cadrate ASR prototype.}
\label{tab:brief_arch_comparison}
\footnotesize
\setlength{\tabcolsep}{4pt}
\begin{tabular}{lll}
\toprule
\textbf{Specification} & \textbf{Adapted Zipformer (Primary)} & \textbf{Cadrate ASR (Prototype)} \\
\midrule
Encoder Backbone & Multi-rate Causal Transformer (6 stacks) & Dual-rate Causal Depthwise CNN--GRU \\
Temporal Resolutions & 50, 25, 12.5, 6.25, 12.5, 25\,Hz & 25\,Hz (fast acoustic) \& 12.5\,Hz (slow context) \\
Cross-Rate Integration & Downsampling, upsampling, bypasses & Causal gated additive channel fusion \\
Decoding Objective & Pruned RNN-T (Greedy / Modified Beam-4) & Framewise CTC (Greedy collapse) \\
Vocabulary \& Precision & 510 BPE (INT8 encoder/joiner, FP32 pred.) & 510 BPE (FP32 / INT8 streaming state) \\
Trainable Parameters & $\sim$66.1M (pretrained + fine-tuned) & $\sim$2.70M (trained from scratch) \\
\bottomrule
\end{tabular}
\end{table}

\section{Experimental Results and Analysis}
\label{sec:results}

\begin{table}[t]
\centering
\caption{Comparison of offline baselines, zero-shot streaming candidates, and our adapted Zipformer configurations across the SAPC2 official Test1 leaderboard and local development splits.}
\label{tab:main_results}
\footnotesize
\setlength{\tabcolsep}{3pt}
\resizebox{\textwidth}{!}{%
\begin{tabular}{llcccc}
\toprule
\textbf{System / Configuration} & \textbf{Evaluation Split} & \textbf{WER (\%)} & \textbf{CER (\%)} & \textbf{TTFT-stable} & \textbf{TTLT / Speed} \\
\midrule
\multicolumn{6}{l}{\textit{Official SAPC2 Track 2 Leaderboard (CPU Streaming, 100-ms chunks)}} \\
SAPC2 Track 2 Challenge Baseline & Official Test1 & 52.77 & 34.59 & --- & 367\,ms \\
\rowcolor{oursbg}\textbf{Ours: Zipformer INT8 (Greedy)} & \textbf{Official Test1} & \textbf{31.73} & \textbf{22.18} & \textbf{1.38\,s} & \textbf{117\,ms} \\
\midrule
\multicolumn{6}{l}{\textit{Offline vs.\ Streaming Paradigms \& Local Development Evaluations (Dev-501 / Dev-100)}} \\
Whisper Large-v3 (Zero-shot Offline) & Dev (Offline) & 36.56 & 15.34 & N/A & RTF $> 1.0$ (CPU) \\
Parakeet RNN-T (Fine-tuned Offline) & Dev (Offline) & 22.22 & 9.67 & N/A & RTF $> 1.0$ (CPU) \\
Zipformer Pretrained (Zero-shot) & Dev-501 (Stream) & 58.20 & 34.91 & N/A & --- \\
Zipformer Fine-tuned (Val Baseline) & Dev-501 (Stream) & 27.48 & 18.90 & N/A & --- \\
Zipformer E19 INT8 (Greedy) & Dev-501 / 100 & 21.74 / 22.02 & --- / 14.70 & $\sim$395\,ms$^{\dagger}$ & 140\,s total \\
\rowcolor{oursbg}\textbf{Zipformer E19 INT8 (Beam-4)} & \textbf{Dev-100} & \textbf{19.47} & \textbf{12.59} & \textbf{$\sim$395\,ms$^{\dagger}$} & \textbf{157\,s total} \\
\textbf{Zipformer E19 INT8 (Beam-4, Pad 1.28s)} & \textbf{Dev-100} & \textbf{19.44} & \textbf{12.58} & --- & \textbf{277\,s total} \\
Cadrate ASR 2.70M (From Scratch) & Local Val & High WER & --- & Ultra-low & Lowest CPU RTF \\
\bottomrule
\end{tabular}}
\vspace{1mm}
\parbox{0.98\textwidth}{\scriptsize $^{\dagger}$Denotes median local Time-to-First-Token (TTFT). Complete 15-configuration decoding ablations and 57-utterance Moonshine v2 benchmarks are reported in Appendix~\ref{app:moonshine}.}
\end{table}

\begin{figure}[t]
    \centering
    \includegraphics[width=\textwidth]{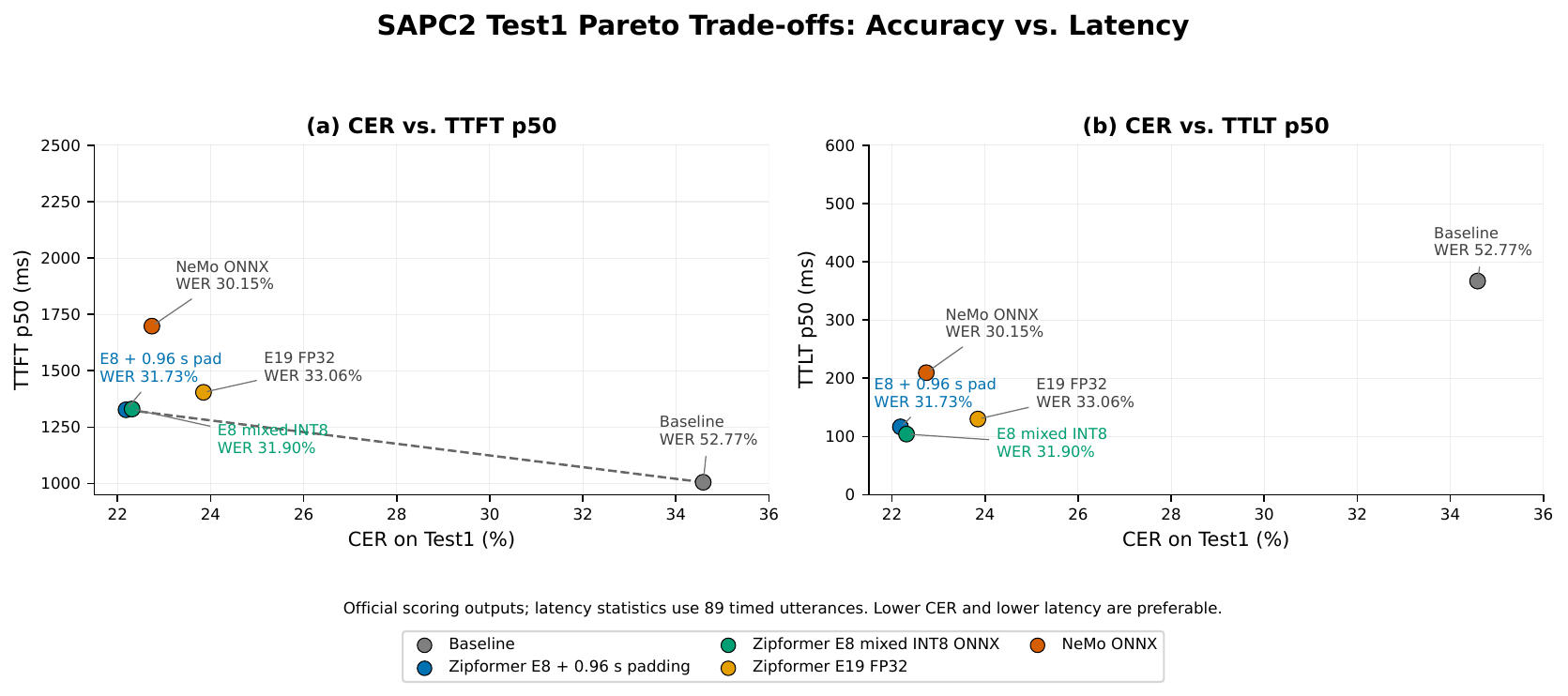}
    \caption{Accuracy-latency trade-offs on SAPC2 Test1 comparing character error rate (CER) against median time to first token (TTFT) and median time to last token (TTLT) across 89 timed utterances. Lower values are preferable.}
    \label{fig:pareto}
\end{figure}

\subsection{Streaming vs.\ Offline Reality and Official Leaderboard Performance}
As shown in Table~\ref{tab:main_results}, heavy offline models such as Whisper Large-v3 (36.56\% WER) and our fine-tuned Parakeet RNN-T (22.22\% WER) perform well with full-utterance context, but fail in the 100-ms CPU streaming harness with Real-Time Factors (RTF) above 1.0. Conversely, a zero-shot streaming Zipformer yields 58.20\% WER on dysarthric speech prior to domain adaptation.

Domain fine-tuning and digit-token transplantation lowered greedy streaming WER to 27.48\% on validation and \textbf{31.73\% WER / 22.18\% CER} on the official SAPC2 Test1 leaderboard—a \textbf{12.41\% absolute CER reduction} over the 34.59\% challenge baseline—with a median TTFT-stable of 1.38\,s and median TTLT of 117\,ms (Figure~\ref{fig:pareto}). On a 100-recording local subset, switching from greedy search (22.02\% WER) to 4-path modified beam search in mixed-precision INT8 further dropped WER to \textbf{19.47\%} (12.59\% CER) with a median local TTFT of $\sim$395\,ms and only a 17\,s increase in total decode time (157\,s vs.\ 140\,s; full 15-run sweep in Appendix~\ref{app:zipformer_sweep}). Meanwhile, our 2.70M-parameter Cadrate ASR prototype achieved lower CPU RTF and P95 chunk latency than Zipformer, but did not generalize well to unseen speakers, suggesting that low compute must be paired with pretrained acoustic representations.

\subsection{Performance Across Clinical Etiologies and Perceptual Characteristics}
\label{sec:perceptual_analysis}

\begin{figure}[t]
    \centering
    \includegraphics[width=\textwidth]{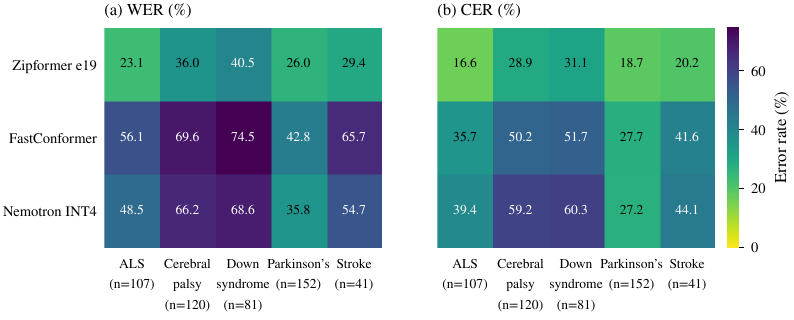}
    \caption{Heatmap of ASR error rates (WER/CER) across clinical etiologies, illustrating strong performance on Parkinson's Disease and ALS versus elevated error rates on Cerebral Palsy and Down Syndrome.}
    \label{fig:etiology_heatmap}
\end{figure}

Breaking errors down by clinical etiology (Figure~\ref{fig:etiology_heatmap}) shows that Zipformer E19 performed best on Parkinson's Disease and ALS (CERs consistently below 20\%), where acoustic patterns remain relatively stable. In contrast, Cerebral Palsy and Down Syndrome were the hardest groups, at 36.0\% and 40.5\% WER (28.9\% and 31.1\% CER), consistent with their greater articulatory and timing variability.

To look past broad clinical labels, we manually audited 437 recordings from the 501-utterance evaluation set across perceptual dimensions of clarity, articulation, fluency, and speech rate (protocol in Appendix~\ref{app:annotation_protocol}). Table~\ref{tab:perceptual_asr} compares Zipformer E19 against FastConformer \cite{rekesh2023fast} and Nemotron INT4 across the eight main perceptual categories ($n \ge 16$; rare categories with $n \le 7$ are in Appendix~\ref{app:annotation_protocol}). Zipformer E19 beats both baselines in every category, by 7--44 percentage points in WER. Crucially, errors track perceived speech clarity closely: Zipformer WER jumps from \textbf{19.30\%} on \textit{Clear} ($n=152$) and \textbf{21.02\%} on \textit{Slow} ($n=21$) speech to \textbf{33.56--35.30\%} on \textit{Imprecise}, \textit{Stammered}, and \textit{Slurred} speech, reaching \textbf{57.28\%} (44.52\% CER) on \textit{Unclear} speech ($n=46$).

\begin{table}[t]
\centering
\caption{ASR performance across manually annotated perceptual speech characteristics ($n \ge 16$) on the 501-utterance evaluation cohort. Lower WER and CER (\%) indicate better recognition.}
\label{tab:perceptual_asr}
\footnotesize
\setlength{\tabcolsep}{6.5pt}
\begin{tabular}{l c cc cc cc}
\toprule
\multirow{2}{*}{\textbf{Perceptual Characteristic}} & \multirow{2}{*}{\textbf{$n$}} & \multicolumn{2}{c}{\textbf{Zipformer E19 (Ours)}} & \multicolumn{2}{c}{\textbf{FastConformer}} & \multicolumn{2}{c}{\textbf{Nemotron INT4}} \\
\cmidrule(lr){3-4} \cmidrule(lr){5-6} \cmidrule(lr){7-8}
& & \textbf{WER} & \textbf{CER} & \textbf{WER} & \textbf{CER} & \textbf{WER} & \textbf{CER} \\
\midrule
Clear                  & 152 & \textbf{19.30} & \textbf{13.78} & 40.15 & 25.32 & 33.03 & 24.70 \\
Slow                   & 21  & \textbf{21.02} & \textbf{14.36} & 42.05 & 25.83 & 28.30 & 23.46 \\
Muffled                & 30  & \textbf{23.08} & \textbf{14.64} & 40.00 & 24.77 & 38.46 & 26.56 \\
Drowsy                 & 25  & \textbf{28.68} & \textbf{21.18} & 67.55 & 45.43 & 49.81 & 39.61 \\
Imprecise articulation & 19  & \textbf{33.56} & \textbf{25.98} & 77.18 & 51.08 & 77.85 & 68.69 \\
Stammered              & 16  & \textbf{33.95} & \textbf{26.18} & 72.84 & 49.34 & 70.37 & 60.13 \\
Slurred                & 48  & \textbf{35.30} & \textbf{26.77} & 68.05 & 47.24 & 62.30 & 54.15 \\
Unclear                & 46  & \textbf{57.28} & \textbf{44.52} & 89.74 & 65.93 & 90.40 & 81.01 \\
\bottomrule
\end{tabular}
\end{table}

\section{Discussion}

Our experiments highlight four practical lessons for building real-time dysarthric ASR. First, \textbf{domain adaptation matters more than model size}. Fine-tuning a compact 66.1M-parameter causal Zipformer with randomized chunk sizes and digit-token transplantation clearly outperformed FastConformer and Nemotron INT4 on the same 501-utterance set, while off-the-shelf Moonshine v2 reached 67.78--74.71\% WER on a separate 57-recording set (Appendix~\ref{app:moonshine}). Architecture alone does not solve disordered speech; direct exposure to dysarthric acoustics is essential.

Second, \textbf{accuracy and output stability pull in opposite directions}. Switching from greedy decoding to 4-path beam search with 1.28\,s tail padding cut local WER by over 2.5\% absolute without retraining. However, beam search revises partial hypotheses as new chunks arrive, widening the gap between the first visible word and the first stable word (TTFT-stable) \cite{shangguan2021dissecting}. For someone using a speech interface, a slightly slower transcript that stays put is often more helpful than an instant transcript that keeps flickering.

Third, \textbf{raw CPU speed cannot replace pretraining}. Mixed-precision INT8 ONNX export allowed our Zipformer to stream smoothly on CPU. While our 2.70M-parameter Cadrate ASR prototype pushed CPU latency and memory state even lower (249\,KiB), training from scratch left it unable to generalize to unseen dysarthric speakers. Low compute cost is only useful once recognition accuracy crosses a practical threshold.

Finally, \textbf{clinical labels hide wide variations in speech clarity}. Our manual audit of 437 recordings showed that WER tracks perceived vocal clarity (19.30\% on clear vs.\ 57.28\% on unclear speech) at least as closely as medical diagnosis. Standardizing perceptual benchmarks alongside clinical etiologies can help pinpoint where streaming decoders break down.

\section{Conclusion and Future Directions}

We presented a domain-adapted causal Zipformer for SAPC2 Track 2, combining multi-chunk fine-tuning, digit-token extension, and synthetic speech augmentation. Our submission achieved 22.18\% CER and 31.73\% WER on official Test1, substantially outperforming the 34.59\% CER baseline, with median TTFT-stable of 1.38\,s and TTLT of 117\,ms. On a 100-recording local subset, beam-4 decoding further reduced WER to 19.47\%. Our perceptual analysis revealed persistent challenges with unclear, slurred, and imprecisely articulated speech, while Cadrate ASR highlighted the trade-off between computational efficiency and recognition accuracy.

Future work will focus on improving robustness across diverse speech characteristics, reducing stable-output latency, and developing lightweight architectures that generalize reliably to unseen speakers. Ultimately, accessible streaming ASR must deliver not only fast predictions, but accurate and stable recognition for people with diverse speech impairments.

\begin{ack}
We thank the organizers of the Speech Accessibility Project Challenge 2 (SAPC2) for providing the dataset, baseline infrastructure, and evaluation platform. We also thank the Department of Computer Science and Engineering (CSE) at Khulna University of Engineering and Technology (KUET) for their research support. The authors declare no external funding or competing financial interests.
\end{ack}

{\small
\setlength{\bibsep}{3pt plus 1pt}
\bibliographystyle{plainnat}
\bibliography{References}
}

\newpage
\appendix

\section{Cadrate ASR: Architectural and Mathematical Specifications}
\label{app:cadrate}
\begin{figure}[h!]
    \centering
    \includegraphics[width=0.98\textwidth]{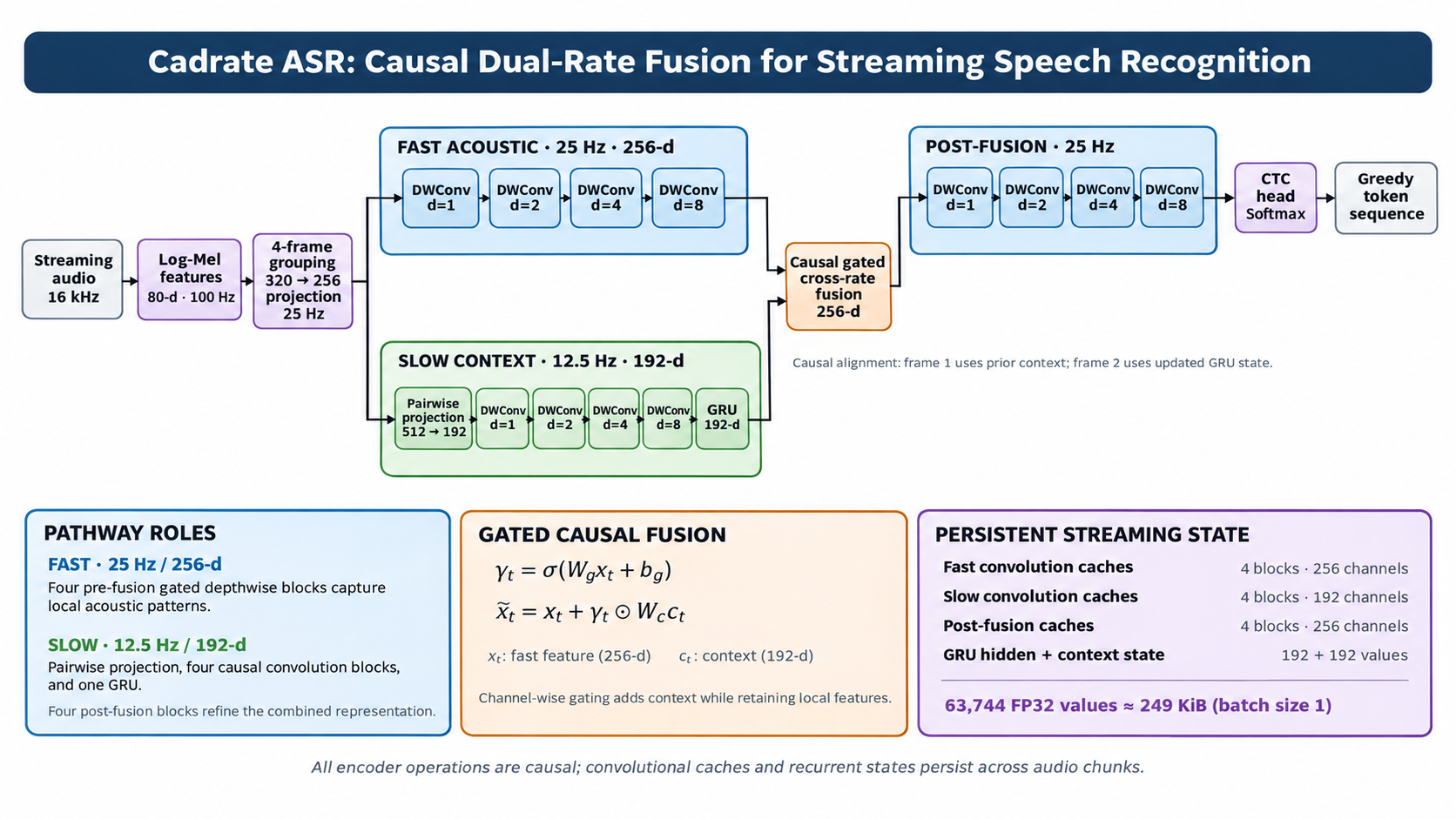}
    \caption{Detailed architecture, pathway roles, gated causal fusion equations, and persistent streaming state breakdown of Cadrate ASR.}
    \label{fig:cadrate_arch}
\end{figure}

This appendix provides the complete mathematical formulation of our proposed Cadrate ASR prototype, including its acoustic frontend, gated depthwise dilated convolutional blocks, slow recurrent contextual pathway, causal cross-rate feature fusion, CTC decoding, and streaming state memory complexity, supplementing Section~\ref{sec:cadrate}.

\subsection{Acoustic Frontend and Frame Grouping}
\label{app:frontend}
The model receives mono audio sampled at 16\,kHz and extracts 80-dimensional log-Mel filterbank features using a 25-ms analysis window and a 10-ms frame shift:
\begin{equation}
    \mathbf{F} = [\mathbf{f}_1,\ldots,\mathbf{f}_N], \qquad \mathbf{f}_t \in \mathbb{R}^{80}.
\end{equation}
To reduce the temporal rate early, four consecutive feature frames are concatenated into a 320-dimensional vector and projected into a 256-dimensional embedding space:
\begin{equation}
    \mathbf{g}_t = [\mathbf{f}_{4t-3}; \mathbf{f}_{4t-2}; \mathbf{f}_{4t-1}; \mathbf{f}_{4t}] \in \mathbb{R}^{320}, \qquad
    \mathbf{x}_t = \operatorname{SiLU}\!\left(\operatorname{LN}(\mathbf{g}_t)\mathbf{W}_{s}+\mathbf{b}_{s}\right).
\end{equation}
This reduces the acoustic feature rate from 100\,Hz to 25\,Hz while preserving fine-grained intra-group frame dynamics.

\subsection{Gated Depthwise Convolutional Blocks}
\label{app:conv}
Both the fast and slow pathways employ gated depthwise temporal convolutional blocks. For an input representation $\mathbf{x}_t$, the block applies Layer Normalization, a linear expansion, and a sigmoid gating mechanism:
\begin{equation}
    [\mathbf{a}_t,\mathbf{b}_t] = \mathbf{W}_{e}\operatorname{LN}(\mathbf{x}_t) + \mathbf{b}_{e}, \qquad
    \mathbf{u}_t = \mathbf{a}_t \odot \sigma(\mathbf{b}_t).
\end{equation}
A causal depthwise convolution with kernel size $k=7$ and dilation factor $d \in \{1, 2, 4, 8\}$ is then applied, followed by a SiLU activation, pointwise projection, and residual connection:
\begin{equation}
    \mathbf{v}_{1:T} = \operatorname{DWConv}_{k=7,d}(\mathbf{u}_{1:T}), \qquad
    \mathbf{y}_t = \mathbf{x}_t + \mathbf{W}_{p}\operatorname{SiLU}(\mathbf{v}_t).
\end{equation}

\subsection{Fast Acoustic Pathway, Slow Contextual Pathway, and Causal Cross-Rate Fusion}
\label{app:dualrate}
The fast acoustic pathway comprises eight convolutional blocks (two groups of four at 25\,Hz). After the first four blocks, the slow pathway downsamples two consecutive fast frames to 12.5\,Hz in a 192-dimensional space and processes them through four causal convolutional blocks followed by a single-layer unidirectional GRU:
\begin{equation}
    \mathbf{s}_j^{(0)} = \mathbf{W}_{d}[\mathbf{x}_{2j-1};\mathbf{x}_{2j}] + \mathbf{b}_{d}, \qquad
    \mathbf{h}_j = \operatorname{GRU}\!\left(\mathbf{s}_j^{(4)},\mathbf{h}_{j-1}\right), \quad \mathbf{h}_j\in\mathbb{R}^{192}.
\end{equation}
To maintain strict causality during cross-rate fusion back into the 25-Hz pathway, odd and even fast frames align with $\mathbf{c}_{2j-1}=\mathbf{h}_{j-1}$ and $\mathbf{c}_{2j}=\mathbf{h}_{j}$, respectively:
\begin{equation}
    \boldsymbol{\gamma}_t = \sigma(\mathbf{W}_{g}\mathbf{x}_t+\mathbf{b}_{g}), \qquad
    \widetilde{\mathbf{x}}_t = \mathbf{x}_t + \boldsymbol{\gamma}_t \odot \mathbf{W}_{c}\mathbf{c}_t.
\end{equation}

\subsection{CTC Prediction, Streaming State Size, and Computational Complexity}
\label{app:state}
The refined representations pass through a softmax layer trained with the Connectionist Temporal Classification (CTC) loss:
\begin{equation}
    \mathbf{P}_t = \operatorname{Softmax}\!\left(\mathbf{W}_{o}\operatorname{LN}(\widetilde{\mathbf{x}}_t)+\mathbf{b}_{o}\right), \qquad
    \mathcal{L}_{\mathrm{CTC}} = -\log \sum_{\boldsymbol{\pi}\in\mathcal{B}^{-1}(\mathbf{y})} \prod_{t=1}^{T} P(\pi_t\mid\mathbf{X}).
\end{equation}
For a convolutional block with kernel size $k=7$ and dilation $d$, the causal cache requires $L_{\mathrm{cache}}=(k-1)d$ past activations per channel. Across all 12 convolutional blocks (two 4-block fast stacks with $C_f=256$ and one 4-block slow stack with $C_s=192$) plus the 192-D GRU state and 192-D retained fusion state, the exact persistent state size is:
\begin{equation}
    \begin{aligned}
    N_{\mathrm{state}} &= 2(256)(6)(1+2+4+8) + (192)(6)(1+2+4+8) + 192 + 192\\
    &= 63{,}744\text{ values} \approx 249\text{ KiB (FP32)}.
    \end{aligned}
\end{equation}
Ignoring constant block factors, the asymptotic time complexity scales linearly with sequence length ($T_s \approx T_f/2$):
\begin{equation}
\label{eq:cadrate_cost}
    \mathcal{C}_{\mathrm{Cadrate}} = \mathcal{O}\!\left(T_f(C_f^2+kC_f+C_fV) + T_s(C_fC_s+C_s^2+kC_s)\right).
\end{equation}
The convolutional modules relate to 1D separable designs in QuartzNet \cite{kriman2020quartznet} and Citrinet \cite{majumdar2021citrinet}, while our dual-rate recurrent context mechanism adapts the global context motivation of ContextNet \cite{han2020contextnet} to strict fixed-state causal streaming. Table~\ref{tab:extended_architecture} provides an extended side-by-side comparison with Zipformer \cite{yao2024zipformer}.

\begin{table}[h]
\centering
\caption{Extended architectural comparison between Zipformer and Cadrate ASR.}
\label{tab:extended_architecture}
\footnotesize
\begin{tabular}{p{0.21\textwidth}p{0.345\textwidth}p{0.345\textwidth}}
\toprule
\textbf{Design Aspect} & \textbf{Zipformer \cite{yao2024zipformer}} & \textbf{Cadrate ASR (Ours)} \\
\midrule
Encoder organization & Multirate Transformer (6 stacks) & Two-pathway causal CNN--GRU \\
Temporal resolutions & 50, 25, 12.5, 6.25, 12.5, and 25\,Hz & 25-Hz fast pathway and 12.5-Hz slow pathway \\
Primary temporal op. & Self-attention and nonlinear attention & Gated depthwise dilated convolution \\
Contextual memory & Attention-based context aggregation & Unidirectional GRU with persistent state \\
Normalization / Act. & BiasNorm and Swoosh activations & LayerNorm and SiLU \\
Inference state & Cached attention states + RNN-T predictor & Fixed 249\,KiB conv/GRU state + last token \\
\bottomrule
\end{tabular}
\end{table}

\section{Moonshine Benchmarks and Zipformer Decoding Ablations}
\label{app:moonshine}

\subsection{Off-the-Shelf Moonshine and Zipformer Exploratory Benchmarks}
To establish an off-the-shelf baseline prior to domain adaptation, we evaluated Moonshine v2 streaming variants \cite{kudlur2026moonshine} and an unadapted streaming Zipformer on a separate 57-recording local cohort (Tables~\ref{tab:moonshine_accuracy} and \ref{tab:moonshine_latency}). Without SAPC2 domain fine-tuning, all off-the-shelf models suffered severe recognition degradation (67.78--74.71\% WER). Furthermore, while Moonshine Tiny and Small emitted initial tokens within 62--124\,ms, frequent hypothesis revisions delayed their stable-first-word proxies to 2.98--4.25\,s.

\begin{table}[h]
\centering
\caption{Zero-shot recognition accuracy on the separate 57-recording exploratory evaluation cohort.}
\label{tab:moonshine_accuracy}
\footnotesize
\setlength{\tabcolsep}{8pt}
\begin{tabular}{l c c c}
\toprule
\textbf{Model Configuration} & \textbf{$n$} & \textbf{WER (\%)} & \textbf{CER (\%)} \\
\midrule
Moonshine ONNX & 57 & 67.78 & 46.64 \\
Moonshine greedy & 57 & 73.11 & 52.67 \\
Off-the-shelf Zipformer & 57 & 73.32 & 51.67 \\
Moonshine Small (pre-fix)$^{a}$ & 57 & 74.71 & 62.39 \\
\bottomrule
\end{tabular}
\vspace{1mm}
\parbox{0.90\textwidth}{\scriptsize $^{a}$Historical result prior to rolling-buffer correction, retained for experimental completeness.}
\end{table}

\begin{table}[h]
\centering
\caption{Exploratory streaming latency measurements (in ms, referenced to audio-send start) on 57 local recordings.}
\label{tab:moonshine_latency}
\footnotesize
\setlength{\tabcolsep}{8pt}
\begin{tabular}{l c r r r}
\toprule
\textbf{Configuration} & \textbf{$n$} & \textbf{First Output (ms)} & \textbf{Stable Proxy (ms)} & \textbf{TTLT (ms)} \\
\midrule
Moonshine ONNX & 57 & 2336 & 2736 & 131 \\
Moonshine greedy & 57 & 2806 & 2825 & 285 \\
Moonshine Tiny & 57 & 62 & 2986 & 671 \\
Moonshine Small & 57 & 124 & 4252 & 3325 \\
Moonshine other & 57 & 146 & 4139 & 3824 \\
Moonshine greedy output & 57 & 2817 & 2825 & 306 \\
Off-the-shelf Zipformer & 57 & 2495 & 2906 & 546 \\
\bottomrule
\end{tabular}
\end{table}

\subsection{Zipformer 15-Configuration Decoding and Padding Sweep}
\label{app:zipformer_sweep}
Table~\ref{tab:zipformer_sweep} details our 15-configuration local ablation on 100 development recordings evaluating numerical precision (INT8 vs.\ FP32), beam width (4, 6, 8, 12), blank penalties, and tail padding. INT8 4-path modified beam search reduced WER from 22.02\% (greedy) to 19.47\% (12.59\% CER) while running $2.9\times$ faster than FP32 beam-4 (157\,s vs.\ 457\,s). Adding 1.28\,s of end-of-utterance padding yielded the best overall accuracy (19.44\% WER, 12.58\% CER) by preventing premature truncation of prolonged dysarthric syllables.

\begin{table}[h]
\centering
\caption{Local Zipformer decoding, precision, blank penalty, and tail-padding sweep on 100 development recordings.}
\label{tab:zipformer_sweep}
\footnotesize
\setlength{\tabcolsep}{9pt}
\begin{tabular}{l r r r}
\toprule
\textbf{Decoding Configuration} & \textbf{WER (\%)} & \textbf{CER (\%)} & \textbf{Total Decode Time (s)} \\
\midrule
INT8, beam 4, pad 1.28\,s & \textbf{19.44} & \textbf{12.58} & 277 \\
INT8, beam 4 & 19.47 & 12.59 & 157 \\
INT8, beam 4, blank 0.5 & 19.53 & 12.64 & 183 \\
INT8, beam 6 & 19.53 & 12.72 & 1086 \\
INT8, beam 4, blank 0.25 & 19.54 & 12.65 & 180 \\
FP32, beam 4 & 19.64 & 12.82 & 457 \\
FP32, beam 8 & 19.67 & 12.81 & 553 \\
INT8, beam 12 & 19.73 & 12.88 & 1496 \\
INT8, beam 4, pad 0.64\,s & 19.96 & 12.84 & 214 \\
INT8, beam 4, blank 0.75 & 20.27 & 13.43 & 204 \\
FP32, greedy & 21.83 & 14.53 & 269 \\
FP32, greedy, blank 0.5 & 21.92 & 14.60 & 409 \\
INT8, greedy baseline & 22.02 & 14.70 & 140 \\
FP32, greedy, blank 1.0 & 22.55 & 15.44 & 2799 \\
FP32, greedy, blank 2.0 & 24.83 & 17.72 & 513 \\
\bottomrule
\end{tabular}
\end{table}

\section{Deterministic 6-Stage Acoustic Distortion Pipeline}
\label{app:augmentation}
To evaluate acoustic hardening against severe channel and environmental distortions \cite{hasan2026make}, we implemented a sequential 6-stage signal processing pipeline detailed in Section~\ref{sec:data}:
\begin{enumerate}
    \item \textbf{Gaussian Noise:} Additive white Gaussian noise ($\sigma = 0.02$) simulating microphone pre-amp hiss.
    \item \textbf{Time Stretching:} A $0.9\times$ phase-vocoder temporal stretch simulating slowed, labored syllable production.
    \item \textbf{Pitch Shifting:} An upward shift of $+2$ semitones introducing vocal tract length variation.
    \item \textbf{Low-Pass Filtering:} A 6th-order Butterworth filter ($4000$\,Hz cutoff) replicating narrowband edge microphones.
    \item \textbf{Discrete Echo:} A single-tap reflection ($0.25$\,s delay, $0.4$ amplitude decay).
    \item \textbf{Multi-Tap Reverberation:} A simulated room impulse response with five cascading delays ($0.03$\,s to $0.22$\,s) and exponentially decaying gains.
\end{enumerate}

\section{Perceptual Speech Annotation Protocol and Rare Subgroups}
\label{app:annotation_protocol}
A total of 437 utterances from the 501-recording evaluation set were manually audited through repeated listening by the authors and categorized along non-mutually-exclusive auditory dimensions: intelligibility (\textit{Clear}, \textit{Unclear}, \textit{Unintelligible}), articulation (\textit{Slurred}, \textit{Imprecise articulation}, \textit{Mumbled}), fluency (\textit{Stammered}, \textit{Shaky}), prosody (\textit{Slow}, \textit{Drowsy}), and channel quality (\textit{Muffled}, \textit{Low volume}). Listening criteria were calibrated using dysarthric speech examples and post-stroke/neurological reference recordings; these tags represent descriptive auditory observations rather than clinical diagnoses. Table~\ref{tab:rare_labels} reports ASR performance on the four rare perceptual categories ($n \le 7$).

\begin{table}[h]
\centering
\caption{ASR performance on low-frequency perceptual speech categories ($n \le 7$).}
\label{tab:rare_labels}
\footnotesize
\setlength{\tabcolsep}{6.5pt}
\begin{tabular}{l c cc cc cc}
\toprule
\multirow{2}{*}{\textbf{Perceptual Characteristic}} & \multirow{2}{*}{\textbf{$n$}} & \multicolumn{2}{c}{\textbf{Zipformer E19 (Ours)}} & \multicolumn{2}{c}{\textbf{FastConformer}} & \multicolumn{2}{c}{\textbf{Nemotron INT4}} \\
\cmidrule(lr){3-4} \cmidrule(lr){5-6} \cmidrule(lr){7-8}
& & \textbf{WER} & \textbf{CER} & \textbf{WER} & \textbf{CER} & \textbf{WER} & \textbf{CER} \\
\midrule
Low volume            & 7 & \textbf{38.24} & \textbf{34.77} & 55.88 & 40.80 & 47.06 & 43.10 \\
Shaky                 & 7 & \textbf{48.05} & \textbf{33.14} & 75.32 & 49.86 & 75.32 & 67.99 \\
Mumbled               & 4 & \textbf{40.30} & \textbf{29.70} & 79.10 & 52.73 & 79.10 & 71.21 \\
Unintelligible speech & 3 & \textbf{66.67} & \textbf{55.89} & 87.04 & 63.88 & 96.30 & 94.68 \\
\bottomrule
\end{tabular}
\end{table}
\newpage
\end{document}